\documentclass[aps,prl,reprint,superscriptaddress,floatfix]{revtex4-2}
\usepackage{graphicx}
\usepackage[utf8]{inputenc} 
\usepackage{amsmath}
\usepackage{amssymb}
\usepackage{ulem}
\usepackage{comment}
\usepackage{slashed}

\usepackage[T1]{fontenc} % if needed
\usepackage{parskip}
\usepackage{bm}         % for bold math characters in a math environment
\usepackage{array}
\usepackage{multirow}   % analogue to \multicolumn
\usepackage{booktabs}   % for fancy looking tables

\usepackage{textcomp}
\usepackage{amssymb}
\usepackage{ulem}
\usepackage{cancel}

\usepackage{enumerate}
\usepackage{ragged2e}

\usepackage{amsmath}
\usepackage{amssymb}
\usepackage{indentfirst}
\usepackage[dvipsnames]{xcolor}
\definecolor{darkred}{rgb}{0.6,0,0}
\makeatletter
\def\label#1{\@bsphack\begingroup\UseHookWithArguments{label}{1}{#1}\protected@write\@auxout{}{\string\newlabel{#1}{{\@currentlabel}{\thepage}{\@currentlabelname}{\@currentHref}{\@kernel@reserved@label@data}}}\endgroup\@esphack}
\let\ltx@label\label
\makeatother
\usepackage[colorlinks=true, allcolors=darkred]{hyperref}
\makeatletter
\AtBeginDocument{\let\NAT@space\relax}
\makeatother
\usepackage{orcidlink}
\usepackage{lineno}

\definecolor{linkcolor}{rgb}{0,0,0.5}
\newcommand {\ignore}[1]{}

\definecolor{bostonuniversityred}{rgb}{0.8, 0.0, 0.0}

\def\gsim{\raise0.3ex\hbox{$\;>$\kern-0.75em\raise-1.1ex\hbox{$\sim\;$}}}
\def\lsim{\raise0.3ex\hbox{$\;<$\kern-0.75em\raise-1.1ex\hbox{$\sim\;$}}}

\usepackage{soul}
\definecolor{mightnightblue}{RGB}{25,25,112}

\definecolor{brown}{rgb}{0.59, 0.29, 0.0}

\def\21{$\mathrm{SU(2)_L \otimes U(1)_Y}$}

\begin{document}
%Journal type compatibility: revtex4

%institutions
\newcommand{\AffI}{Instituto de Física, Universidad Nacional Autónoma de México, A.P. 20-364, Ciudad de México 01000, México}
\newcommand{\AffII}{Institute for Data Processing and Electronics, Karlsruhe Institute of Technology, Hermann-von-Helmholtz-Platz 1 76344, Eggenstein-Leopoldshafen - Germany}
\newcommand{\AffIII}{INFN Sezione di Ferrara, Via Saragat 1, 44122 Ferrara, Italy}
\newcommand{\AffIV}{Dipartimento di Fisica, Sapienza Università di Roma, P. le A. Moro 2, 00185 Roma, Italy}
\newcommand{\AffV}{INFN Sezione di Roma, P.le A. Moro 2, 00185 Roma, Italy}
\newcommand{\AffVI}{INFN Laboratori Nazionali del Gran Sasso, 67100 Assergi (AQ) - Italy}
\newcommand{\AffVII}{Dipartimento di Ingegneria Industriale e dell’Informazione e di Economia (DIIIE), Università degli Studi dell’Aquila, Piazzale Ernesto Pontieri, 1, Monteluco di Roio, 67100, L’Aquila, Italy}
\newcommand{\AffVIII}{Université Grenoble Alpes, CNRS, Grenoble INP, Institut Néel, 38000 Grenoble, France}
\newcommand{\AffIX}{INFN - TIFPA, Via Sommarive 14, 38123 Povo (Trento) Italy}
\newcommand{\AffX}{INFN Sezione di Pisa, Largo Bruno Pontecorvo 3, 56127 Pisa, Italy}
\newcommand{\AffXI}{Dipartimento di Fisica e Scienze della Terra, Università di Ferrara, Via Saragat 1, 44100 Ferrara - Italy}
\newcommand{\AffXII}{Dipartimento di Fisica "Enrico Fermi", Università di Pisa, Largo Bruno Pontecorvo 3, 56127 Pisa, Italy}
\newcommand{\AffXIII}{Gran Sasso Science Institute, Viale F. Crispi, 7 67100 L'Aquila}

%authors
\author{A.~Acevedo-Rentería\orcidlink{0009-0003-1055-9377}}\email{renteriacevedo@estudiantes.fisica.unam.mx}\affiliation{\AffI}
\author{L.~E.~Ardila-Perez\orcidlink{0000-0002-7485-8267}}\affiliation{\AffII}
\author{L.~Bandiera\orcidlink{0000-0002-5537-9674}}\affiliation{\AffIII}
\author{C.~Bonomo\orcidlink{0009-0001-0336-3857}}\affiliation{\AffIV}\affiliation{\AffV}
\author{J.~Brunetti}\affiliation{\AffVI}\affiliation{\AffVII}
\author{G.~Bruni\orcidlink{0009-0004-8680-5973}}\affiliation{\AffIV}\affiliation{\AffV}
\author{M.~Calvo\orcidlink{0000-0002-8752-6325}}\affiliation{\AffVIII}
\author{M.~Cappelli\orcidlink{0009-0002-6148-5964}}\email{matteo.cappelli@roma1.infn.it}\affiliation{\AffIV}\affiliation{\AffV}
\author{R.~Caravita\orcidlink{0000-0002-8189-8814}}\affiliation{\AffIX}
\author{F.~Carillo\orcidlink{0000-0002-7563-8960}}\affiliation{\AffX}
\author{F.~Cescato~}\affiliation{\AffIII}\affiliation{\AffXI}
\author{U.~Chowdhury\orcidlink{0000-0002-1857-2598}}\affiliation{\AffVIII}
\author{D.~A.~Crovo\orcidlink{0009-0000-2521-8901}}\affiliation{\AffII}
\author{A.~Cruciani\orcidlink{0000-0003-2247-8067}}\affiliation{\AffV}
\author{W.~D'Ambrogio}\affiliation{\AffVI}\affiliation{\AffVII}
\author{A.~D’Addabbo\orcidlink{0000-0003-2668-962X}}\affiliation{\AffVI}
\author{M.~De~Lucia\orcidlink{0000-0002-0519-9149}}\affiliation{\AffX}\affiliation{\AffXII}
\author{G.~Del~Castello\orcidlink{0000-0001-7182-358X}}\affiliation{\AffV}
\author{M.~del~Gallo~Roccagiovine\orcidlink{0009-0006-5861-7443}}\affiliation{\AffIV}\affiliation{\AffV}
\author{D.~Delicato\orcidlink{0009-0005-0516-6872}}\affiliation{\AffIV}\affiliation{\AffV}\affiliation{\AffVIII}
\author{F.~Ferraro\orcidlink{0000-0002-2031-7879}}\affiliation{\AffVI}
\author{M.~Folcarelli\orcidlink{0009-0009-7799-2515}}\affiliation{\AffIV}\affiliation{\AffV}
\author{S.~Fu\orcidlink{0000-0001-8509-6424}}\affiliation{\AffVI}
\author{R.~Gartmann\orcidlink{0000-0003-3791-0051}}\affiliation{\AffII}
\author{M.~Grassi\orcidlink{0000-0002-5551-1145}}\affiliation{\AffX}
\author{V.~Guidi\orcidlink{0000-0003-4001-8064}}\affiliation{\AffIII}\affiliation{\AffXI}
\author{D.~Helis\orcidlink{0000-0002-9111-0541}}\affiliation{\AffVI}
\author{T.~Lari\orcidlink{0009-0003-7836-4779}}\affiliation{\AffX}\affiliation{\AffXII}
\author{L.~Malagutti\orcidlink{0000-0002-0996-3095}}\affiliation{\AffIII}
\author{A.~Mazzolari\orcidlink{0000-0003-0804-6778}}\affiliation{\AffIII}\affiliation{\AffXI}
\author{A.~Monfardini\orcidlink{0000-0001-5337-5533}}\affiliation{\AffVIII}
\author{T.~Muscheid\orcidlink{0000-0002-1108-7784}}\affiliation{\AffII}
\author{D.~Nicolò\orcidlink{0000-0001-6414-946X}}\affiliation{\AffX}\affiliation{\AffXII}
\author{F.~Paolucci\orcidlink{0000-0001-8354-4975}}\affiliation{\AffX}\affiliation{\AffXII}
\author{D.~Pasciuto\orcidlink{0000-0001-8088-9716}}\affiliation{\AffV}
\author{L.~Pesce\orcidlink{0009-0001-5659-4691}}\affiliation{\AffIV}\affiliation{\AffV}
\author{C.~Puglia\orcidlink{0000-0003-1493-0148}}\affiliation{\AffX}
\author{D.~Quaranta\orcidlink{0009-0000-2954-4456}}\affiliation{\AffIV}\affiliation{\AffV}
\author{C.~M.~A.~Roda\orcidlink{0000-0002-3020-4114}}\affiliation{\AffX}\affiliation{\AffXII}
\author{S.~Roddaro\orcidlink{0000-0002-4707-1434}}\affiliation{\AffX}\affiliation{\AffXII}
\author{M.~Romagnoni\orcidlink{0000-0002-2775-6903}}\affiliation{\AffIII}
\author{G.~Signorelli\orcidlink{0000-0001-8262-8245}}\affiliation{\AffX}\affiliation{\AffXII}
\author{F.~Simon\orcidlink{0000-0002-5978-0289}}\affiliation{\AffII}
\author{G.~Spina}\affiliation{\AffXII}
\author{A.~Tartari\orcidlink{0000-0003-3082-138X}}\affiliation{\AffX}
\author{E.~Vázquez-Jáuregui\orcidlink{0000-0003-4195-0961}}\email{ericvj@fisica.unam.mx}\affiliation{\AffI}
\author{M.~Vignati\orcidlink{0000-0002-8945-1128}}\affiliation{\AffIV}\affiliation{\AffV}
\author{K.~Zhao\orcidlink{0009-0001-3423-5882}}\affiliation{\AffVI}\affiliation{\AffXIII}

\makeatletter
\def\bullkid@presentemail#1#2{%
  \begingroup
    \csname c@\@mpfn\endcsname#1\relax
    \def\@thefnmark{\frontmatter@thefootnote}%
    \Hy@raisedlink{\hyper@anchorstart{frontmatter.#1}\hyper@anchorend}%
    \@makefnmark\hspace{0.5em}#2\par
  \endgroup
}
\def\frontmatter@footnote@produce{%
  \begingroup
    \footnotesize\centering
    \let\@TBN@opr\bullkid@presentemail
    \@FMN@list
    \global\let\@FMN@list\@empty
  \endgroup
}

\makeatother

%\linenumbers
%\preprint{???}

\title{Limits on Sub-GeV Dark Matter--Nucleus Electromagnetic Interactions with the BULLKID detector operated on surface}

\date{\today}

\begin{abstract}
Constraints on electromagnetic dark matter properties are derived using data collected with the BULLKID cryogenic silicon detector prototype operated on surface at the Sapienza University of Rome. The detector combines a highly segmented monolithic silicon target with phonon-mediated kinetic inductance detectors, reaching an energy threshold of $155$~eV. From an exposure of $(3.79 \pm 0.04)~\mathrm{g\cdot days}$, upper limits at 90\% confidence level are derived for anapole, magnetic dipole, electric dipole, millicharge, and charge-radius interactions within a non-relativistic effective field theory framework. To our knowledge, these are the first constraints on photon-mediated dark matter--nucleus interactions from a silicon target, from a detector operated above ground, and directly derived from acquired experimental data down to 0.55~GeV/$c^2$ masses. 
\end{abstract}

\maketitle


%\tableofcontents

\section{\label{sec:introduction}Introduction}

Direct searches for particle dark matter (DM) have achieved remarkable sensitivity over the past decade, yet no conclusive non-gravitational signal has been observed~\cite{LZ2025,XENONnT2025,SuperCDMS2018,CRESST2019,XENONnTLightDM2025}. Most experimental constraints have traditionally focused on weakly interacting massive particles with masses above a few $\mathrm{GeV}/c^2$, where nuclear recoil energies at the keV scale can be detected with multi-ton noble-liquid detectors~\cite{XENONnT2025,LZ2025,PandaX:2024qfu}. As a consequence, the parameter space for heavy DM candidates interacting through standard spin-independent or spin-dependent couplings is now strongly constrained~\cite{Baudis_2025}.

For DM masses below a few GeV/$c^2$, and particularly in the sub-GeV regime, nuclear recoil energies are confined below hundreds of eV, making the detector energy threshold a critical factor in determining experimental sensitivity and favoring cryogenic solid-state technologies~\cite{DAMIC2020,SENSEI2025,EDELWEISS2020,CRESST:2022lqw}. Although electrically neutral, DM particles may couple electromagnetically through higher-order form factors such as an anapole moment, magnetic or electric dipole moments, an effective millicharge, or a finite charge radius. Some of these interactions, such as the millicharge and the dipole moments enhance scattering rates at low momentum transfer and can dominate the phenomenology of light DM~\cite{Sigurdson2004,POSPELOV2000181,Nobile_2014,Hisano2020,Barger2011}. This behavior is particularly relevant for sub-GeV DM searches, where the typical momentum transfer is small and conventional contact interactions become strongly suppressed by scattering kinematics and difficult to detect without a low energy threshold.

Photon-mediated scenarios can be interpreted with a non-relativistic effective field theory (NREFT), which encodes the dependence of DM--nucleus scattering on momentum transfer, relative velocity, and spin degrees of freedom~\cite{Fan_2010,fitzpatrick_effective_2013}. Within this framework, electromagnetic DM properties map onto a restricted set of effective operators, enabling a unified treatment of anapole, electric and magnetic dipole, millicharge, and charge-radius interactions, and facilitating a direct comparison between experiments using the same operator basis. Electromagnetic interactions mediated by operators with explicit momentum dependence can therefore provide enhanced sensitivity in low-threshold experiments employing light target nuclei. Recent phenomenological studies have shown that low-threshold nuclear-recoil experiments may already provide sensitivity to photon-mediated dark matter interactions in the sub-GeV regime through reinterpretations based on publicly available experimental results~\cite{Baryakhtar:2025}.

Cryogenic detectors based on light target nuclei provide a complementary approach to noble-liquid experiments due to their low nuclear recoil threshold and enhanced sensitivity to interactions that increase at small momentum transfer. In particular, silicon detectors are well suited to probe low-mass DM, where scattering off heavy nuclei becomes kinematically suppressed.

This work presents constraints on electromagnetic dark matter properties using data from BULLKID~\cite{Cruciani:2022mbb}, a cryogenic detector array based on silicon absorbers read out with phonon-mediated kinetic inductance detectors (KIDs). With its highly segmented monolithic silicon target and a single microwave readout feedline, the detector constitutes a fully active and scalable low-threshold architecture for rare-event searches. The measurement considered in this analysis was performed on surface at the Sapienza University of Rome, with a moderate lead shielding~\cite{delicato2026}. In order to increase the sensitivity to light DM, a new analysis technique to lower the energy threshold based on a multi-dimensional channel filtering is implemented.  Limits are derived on anapole, magnetic dipole, electric dipole, millicharge, and charge-radius interactions, covering DM masses down to $0.55$~GeV/$c^2$, a region so far constrained mainly through the Migdal effect, electron recoils, or recasts of published data~\cite{Baryakhtar:2025}.

\section{\label{sec:photonDM}Non-relativistic effective field theory}

The interpretation of photon-mediated dark matter interactions is formulated within the NREFT framework, which provides a systematic description of elastic dark matter--nucleus scattering at the momentum transfers relevant for direct detection~\cite{fitzpatrick_effective_2013}. In this approach, the scattering amplitude is expressed in terms of a finite set of Galilean-invariant operators.

For the electromagnetic properties considered in this work, only a subset of non-relativistic operators contributes. These operators capture the characteristic momentum and velocity dependence arising from photon exchange. The interaction is written as
\begin{equation}
\mathcal{L}_{\rm NR} = \sum_{N=p,n}\ \sum_{i} c_i^N\,\mathcal{O}_i ,
\end{equation}
with the operator basis of Ref.~\cite{fitzpatrick_effective_2013}, where the sum runs over the two nucleon species, $N = p$ and $N = n$. Only $\mathcal{O}_1$, $\mathcal{O}_4$, $\mathcal{O}_5$, $\mathcal{O}_6$, $\mathcal{O}_8$, $\mathcal{O}_9$ and $\mathcal{O}_{11}$ contribute, built from the momentum transfer $\vec{q}$, the transverse relative velocity $\vec{v}^{\perp}$, and the spin operators of the dark matter particle and the nucleon. The coefficients $c_i^N$ encode the couplings to protons and neutrons in photon-mediated interactions.

The standard halo model is adopted in the calculation of the expected dark matter signal. The local dark matter density is taken as $\rho_{\chi}=0.3~\mathrm{GeV}/c^2\,\mathrm{cm}^{-3}$, with a galactic escape velocity $v_{\mathrm{esc}}=544~\mathrm{km/s}$, an Earth velocity relative to the halo of $v_{\mathrm{E}}=249~\mathrm{km/s}$, and a characteristic halo velocity $v_0=238~\mathrm{km/s}$~\cite{Baxter2021}.

Scattering rates for the relevant operators are computed using the \textsc{WIMpy} framework~\cite{WIMpy-code}, which evaluates nuclear response functions and recoil spectra within the NREFT formalism. Rates are evaluated with the $^{28}$Si ($J = 0$) responses; including
$^{29}$Si ($4.7\%$, $J = 1/2$) and $^{30}$Si ($3.1\%$, $J = 0$) at natural
abundance changes the limits by less than 1\%, since the spin-dependent
operators contribute only through $^{29}$Si. Independent cross-checks performed with the \texttt{dmdd} package~\cite{Gluscevic_2015} show consistent results for all operators relevant to photon-mediated interactions. 

\section{\label{sec:em}Electromagnetic moments}

Photon-mediated interactions of dark matter provide a well-defined class of scenarios in which scattering off    nuclei is governed by electromagnetic form factors. In this work, these properties are described by an effective relativistic Lagrangian that includes the leading electromagnetic couplings of a fermionic DM particle,
\begin{align}
\mathcal{L}_{\rm EM} =\;&
C_{\mathcal{A_{\chi}}}\,
\bar{\chi}\gamma^{\mu}\gamma^{5}\chi\,\partial^{\nu}F_{\mu\nu}
\nonumber\\
&+\frac{\mu_{\chi}}{2}\,
\bar{\chi}\sigma^{\mu\nu}\chi F_{\mu\nu}
+\frac{i d_{\chi}}{2}\,
\bar{\chi}\sigma^{\mu\nu}\gamma^{5}\chi F_{\mu\nu}
\nonumber\\
&+ e\,\varepsilon_{\chi}\,
\bar{\chi}\gamma^{\mu}\chi A_{\mu}
+b_{\chi}\,
\bar{\chi}\gamma^{\mu}\chi\,\partial^{\nu}F_{\mu\nu}\, ,
\end{align}
where $C_{\mathcal{A_{\chi}}}$ denotes the anapole coupling, $\mu_{\chi}$ and $d_{\chi}$ are the magnetic and electric dipole moments, $\varepsilon_{\chi}$ is the fractional electric charge, and $b_{\chi}$ parametrizes the DM charge-radius interaction.

Photon exchange generates the non-relativistic coefficients
%~\cite{Ibarra2025,PICO2022}
%
\begin{align}
c_1^N &= e\mathcal{Q}_N\left(\frac{\mu_\chi}{2m_\chi}
        + \frac{e\,\varepsilon_\chi}{q^2} + b_\chi\right), &
c_4^N &= \frac{e\,g_N}{m_N}\,\mu_\chi, \nonumber\\
c_5^N &= \frac{2e\mathcal{Q}_N m_N}{q^2}\,\mu_\chi, &
c_6^N &= -\frac{e\,g_N m_N}{q^2}\,\mu_\chi, \nonumber\\
c_8^N &= 2e\mathcal{Q}_N\,C_{A\chi}, &
c_9^N &= -e\,g_N\,C_{A\chi}, \nonumber\\
c_{11}^N &= \frac{2e\mathcal{Q}_N m_N}{q^2}\,d_\chi,
\label{eq:c_N}
\end{align}
with $N = p,n$, $\mathcal{Q}_p = 1$, $\mathcal{Q}_n = 0$, $g_p = 5.59$ and $g_n = -3.83$, and $q$ the momentum transfer. These follow the operator basis of Ref.~\cite{fitzpatrick_effective_2013} and the coupling convention of Ref.~\cite{Baryakhtar:2025}, and enter the recoil spectrum through the nuclear response functions, evaluated for the silicon isotopes.

The use of the same non-relativistic operator basis adopted in recent analyses~\cite{PhysRevD.106.042004,PhysRevD.102.082001,PandaX4T} allows a comparison with existing results, while the low energy threshold of the BULLKID detector makes it well suited to interactions characterized by long-range or momentum-suppressed behavior. The resulting limits on anapole, electric and magnetic dipole, millicharge, and charge-radius properties are presented in this work.

\section{\label{sec:bullkid}The BULLKID prototype detector}

\begin{figure}[!h]
    \centering
    \includegraphics[width=\columnwidth]{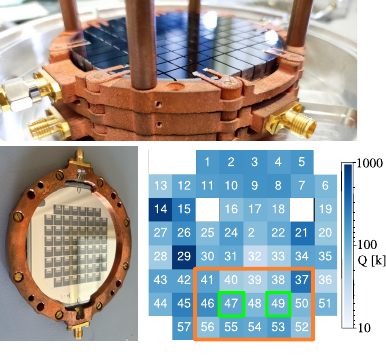}
    \caption{Top: the BULLKID prototype detector in its copper holder, on the side where the carved silicon dice are visible. Bottom: detector side with the lithographed KIDs (left) and map with all the identified resonators and their quality factors (right). The resonators used for the spectrum evaluation are highlighted in green, while the other KIDs inside the cluster highlighted in orange are also acquired and used as vetoes. Figure readapted from~\cite{delicato2026}.}
    \label{fig:detector}
    
\end{figure}

The BULLKID prototype detector consists of 60 silicon cubic absorbers, each with a mass of $0.34~\mathrm{g}$, diced in a single $5~\mathrm{mm}$-thick silicon wafer. A 0.5 mm thick common supporting disk ensures a monolithic yet highly segmented structure, providing a fully active detection volume with self-vetoing capabilities~\cite{Delicato:2024adb}. Each die is read out with an aluminum superconducting KID~\cite{Day:2003qrt}. The detector is shown in Fig.~\ref{fig:detector}.

Energy deposited in an absorber generates athermal phonons that propagate through the silicon crystal and are collected by the corresponding KID (and partially by neighbouring KIDs due to phonon leakage between the dice~\cite{Folcarelli:2025ezj}). Phonon absorption modifies the kinetic inductance of the resonators, producing a measurable shift in their resonance frequency~\cite{Gao}. All channels in an array are read out through a single microwave feedline, enabling a stable and simultaneous data acquisition across the array. The detector is operated at a base temperature of approximately $20~\mathrm{mK}$ in a dry $^3$He/$^4$He dilution refrigerator.

The BULLKID-DM experiment, currently under development for operation at Laboratori Nazionali del Gran Sasso (LNGS), will exploit this detector technology for a direct DM search by increasing the number of absorbers from 60 to more than 2300 and by operating in an ultra low background environment~\cite{Folcarelli:2026wkv}. 

\section{\label{sec:analysis}Measurement and Data Analysis}

The analysis presented here uses data collected with the BULLKID prototype during above-ground operation at the Sapienza University of Rome~\cite{delicato2026}. The data were acquired for 290~live~hours with the simultaneous operation of a cluster of 15 dice. Among these, two dice were used for the energy spectrum estimation, resulting in a total mass of 0.68 g, while the others served as veto, as represented in the scheme in Fig.~\ref{fig:detector}. A mild shielding configuration made of lead, both inside and outside the cryostat, allowed to reach a background level of $(\!6.8 \pm 0.4 \pm 0.1) \times 10^{4}$~counts/keV kg days (DRU) from $\sim\!600$ eV up to 2 keV~\cite{delicato2026}. 

In order to achieve a further lower energy threshold, a new analysis of this dataset has been performed. Given a waveform in a main die, its amplitude is reconstructed with a multi-dimensional matched filter algorithm~\cite{NUCLEUS:2026utx}, that combines the waveforms acquired simultaneously in the dice of the entire cluster. This procedure results in a single filtered signal, which in the frequency domain reads:
\begin{equation*}
    \tilde{v}_{\rm filt}(f) = \frac{1}{K}\sum_{i,j=1}^{M}\,\tilde{s}^*_i(f)\hat{N}^{-1}_{ij}(f) \tilde{v}_j(f)\,,
\end{equation*}
where $v$ are the waveforms, $s$ are the template signals, $\hat{N}$ is the noise covariance matrix, the subscripts $i,j$ indicate the channels, the tilde denotes the Fourier transform, $M$ is the total number of channels acquired (15 in this case) and $K$ is a normalization constant obtained by filtering the template pulses and rescaling the unfiltered pulse amplitude in the main die. The template signals are obtained by averaging many waveforms in each channel, resulting from interactions in the main die. The energy of the events is given by the amplitude of $v_{\rm filt}$ in the time domain, after a calibration procedure based on X and $\gamma$-rays peaks induced by the internal lead shield~\cite{delicato2026}.

The baseline energy resolution is evaluated from the energy distribution of filtered noise events. With respect to the standard 1-dimensional matched filter, this procedure provides a better baseline resolution since it accounts for the noise correlation in different sensors. In particular, the resolution is ($31.25 \pm 0.05$) eV and ($30.95 \pm 0.05$) eV on the two main dice respectively, with an improvement of $\sim$ 9\% with respect to the previous analysis~\cite{delicato2026}. An energy threshold of 155 eV, corresponding roughly to 5 times the baseline resolution, is adopted for this analysis.

\begin{figure}[htpb]
    \centering
    \includegraphics[width=\columnwidth]{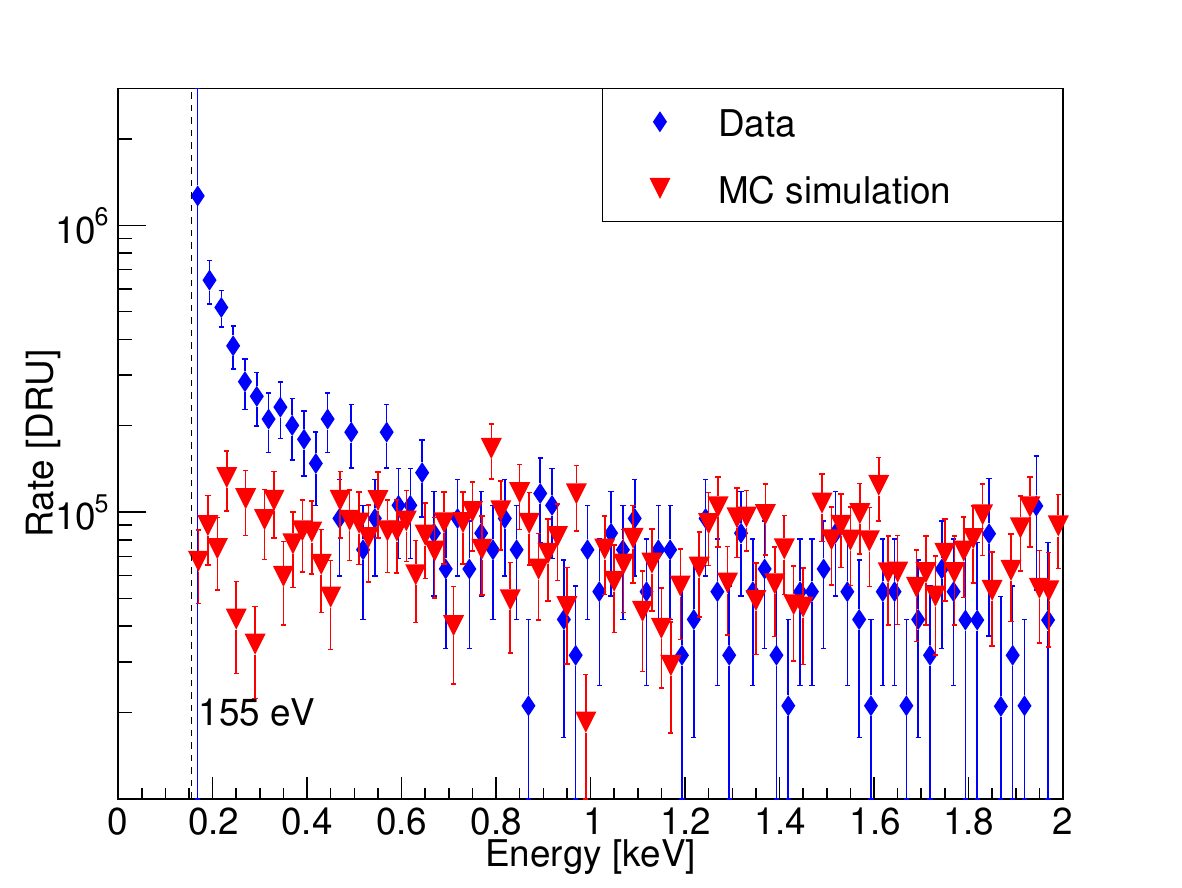}
    \caption{Background data (blue) and MC simulation (red) energy spectra of the BULLKID prototype operated on surface with mild shield, in the energy range [0.155, 2] keV. A flat background of $(\!6.8 \pm 0.4 \pm 0.1) \times 10^{4}$ DRU is measured above 600 eV, below which a rise not compatible with the simulation is observed~\cite{delicato2026}.}
    \label{fig:spectrum}  
\end{figure}

The energy spectrum of physical events from threshold up to 2 keV is displayed in Fig.~\ref{fig:spectrum}. After quality cuts and correcting for cut and trigger efficiency, the final exposure is $(3.79\pm0.04)$ g$\cdot$days, where the statistical uncertainty is dominated by the cut efficiencies of $\sim$50\% on both dice. The efficiencies are evaluated using pulses from a room temperature LED source, as described in Ref.~\cite{delicato2026}. The contribution of noise over-fluctuations on the event rate, which can be estimated by triggering on under-fluctuations~\cite{Delicato:2023wrg}, has been statistically subtracted from the energy spectrum. The uncertainty on the first bin reflects the fact that this subtraction gave $(\!3.0 \pm 0.8) \times 10^{6}$ DRU and one channel and $(\!-0.5 \pm 0.6) \times 10^{6}$ DRU on the other.

The expected energy spectrum of background events presented in Fig.~\ref{fig:spectrum} is evaluated using a detailed \textsc{Geant4}~\cite{Geant4,Geant4Update} simulation of the experimental setup, including the cryostat, detector holder and lead shieldings. The simulation incorporates the dominant external and internal background sources relevant for surface operation, namely environmental $\gamma$ rays, cosmogenic muons, fast neutrons, and $^{210}$Pb contamination in the inner lead shield. The environmental $\gamma$-ray and neutron fluxes are obtained from dedicated measurements performed at the laboratory using a NaI crystal detector~\cite{Cardani2021} and a DIAMON neutron spectrometer~\cite{Pola2020}, respectively. The muon component is modeled using the CRY package~\cite{Hagmann:2007}. The simulated background is dominated by environmental $\gamma$ radiation and $^{210}$Pb contamination in the inner lead shield, with neutrons and cosmogenic muons providing subdominant contributions.

The data show a clear rise below $\sim\!600$~eV whose origin is not established. It is not reproduced by the background simulation and could originate from unmodelled particle backgrounds or from solid-state effects of the kind invoked for the low-energy excess observed in other cryogenic detectors~\cite{EXCESS2022, Baxter:2025odk}, although it does not share some of the key traits of that excess~\cite{delicato2026}. No model is assumed for this component and no subtraction is applied. All events in the window $[0.155,\,2]$~keV are treated as signal candidates.

Upper limits on the photon-mediated couplings are set with the optimum interval method~\cite{Yellin2002,Yellin2007}, which does not require a background model. For a given dark matter mass and coupling, the predicted differential rate $dR/dE$ is convolved with the detector energy resolution and multiplied by the trigger and selection efficiency $\varepsilon(E)$. The total expected number of signal events in the analysis window $[E_1,E_2]$ is
\begin{equation}
\mu = \mathcal{E}\int_{E_1}^{E_2}\varepsilon(E)\,\frac{dR}{dE}\,dE ,
\end{equation}
with $\mathcal{E}$ the exposure before efficiency corrections, and the cumulative expectation is
\begin{equation}
x(E) = \mathcal{E}\int_{E_1}^{E}\varepsilon(E')\,\frac{dR}{dE'}\,dE' ,
\end{equation}
so that $x(E_2)=\mu$. The observed events, taken unbinned and without efficiency correction, are ordered in energy and mapped onto $x$. For any interval bounded by two observed events and containing $n$ events, the expected signal in that interval is $x_n = x(E_{\rm high}) - x(E_{\rm low})$. The optimum interval statistic is $C_{\max} = \max_n C_n(x_n,\mu)$, where $C_n$ is the probability that, for a pure signal spectrum of total expectation $\mu$, the largest interval containing $n$ events has an expected signal below $x_n$~\cite{Yellin2002}. A large $C_{\max}$ identifies an interval holding fewer events than the signal hypothesis predicts, and therefore the region least contaminated by background. The 90\% confidence level limit is the smallest coupling for which $C_{\max}$ exceeds the 90th percentile of its distribution, obtained from Monte Carlo experiments with the same $\mu$; this percentile accounts for the scan over intervals.

\section{\label{sec:results}Results}
\begin{figure*}[t]
\centering

\includegraphics[width=0.99\textwidth]{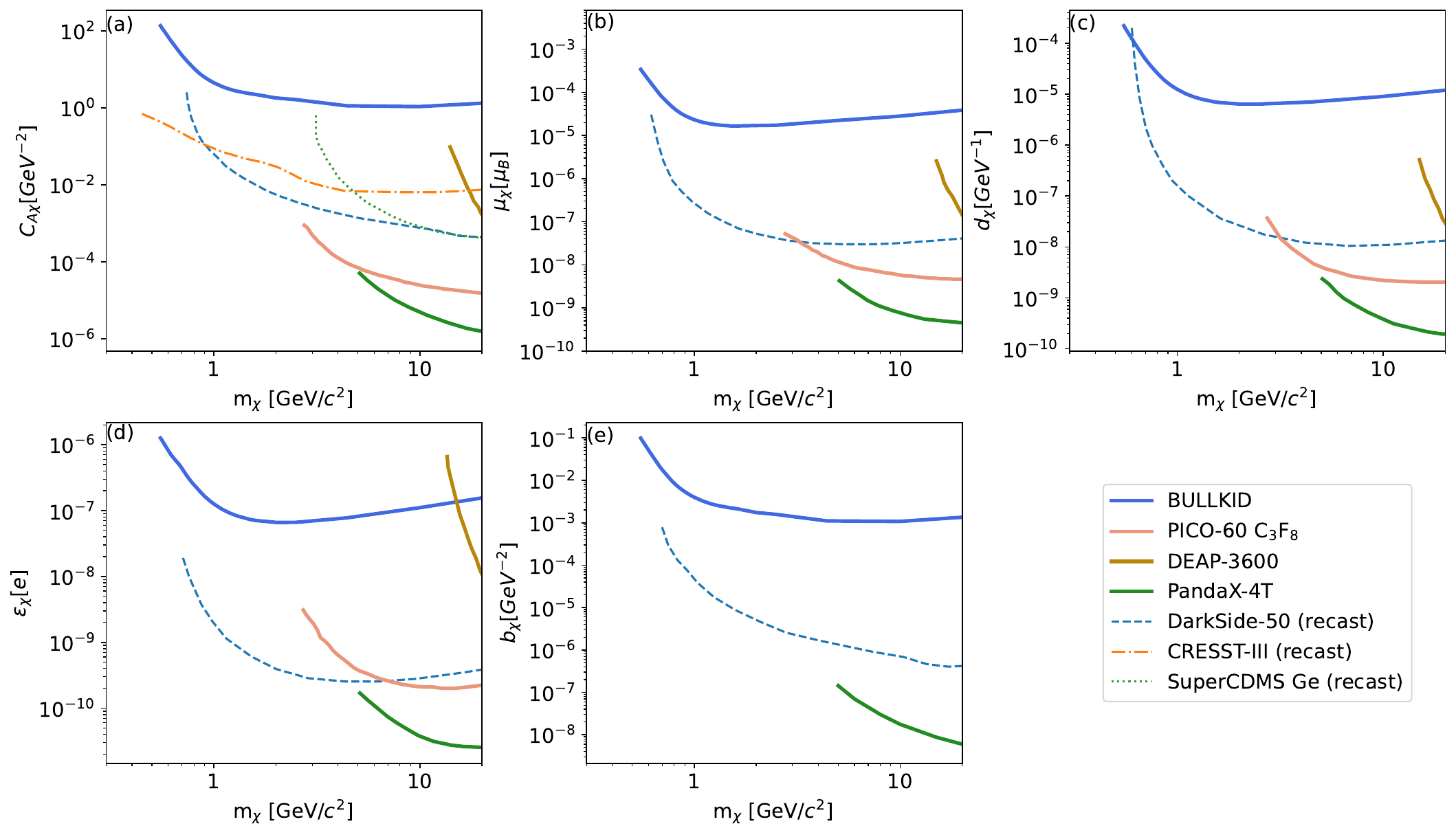}
\caption{
Upper limits at 90\% confidence level on photon-mediated dark matter interactions derived from BULLKID data for (a) anapole moment, (b) magnetic dipole moment, (c) electric dipole moment, (d) millicharge, and (e) charge-radius interactions. Limits from PICO-60 C$_3$F$_8$~\cite{PhysRevD.106.042004}, DEAP-3600~\cite{PhysRevD.102.082001}, and PandaX-4T~\cite{PandaX4T} are also shown where available. Limits for DarkSide-50, recast in terms of photon-mediated interactions in Ref.~\cite{Baryakhtar:2025}, and for CRESST-III and SuperCDMS Ge~\cite{SuperCDMS2014}, recast for the anapole interaction in Ref.~\cite{IbarraNagai2023}, are also shown. The BULLKID limits are the first for these interactions from a silicon target and extend down to 0.55~GeV/$c^2$.}
\label{fig:limits}
\end{figure*}

The resulting limits for the different photon-mediated dark matter interactions considered in this work are reported in Fig.~\ref{fig:limits}.

At $m_\chi = 1~\mathrm{GeV}/c^{2}$ the 90\% confidence level upper limits are
$\mathcal{C}_{A\chi} < 4.5~\mathrm{GeV}^{-2}$,
$\mu_\chi < 2.3\times10^{-5}~\mathrm{\mu_B}$, 
$d_\chi < 1.2\times10^{-5}~\mathrm{GeV}^{-1}$,
$\varepsilon_\chi < 1.2\times10^{-7}$ and
$b_\chi < 4.0\times10^{-3}~\mathrm{GeV}^{-2}$.
Exclusion curves are shown down to $m_\chi = 0.55$~GeV/$c^2$, where the maximum recoil energy equals the analysis threshold.
PICO-60, DEAP-3600 and PandaX-4T lose sensitivity below $\sim 3-5$~GeV/$c^2$ because of their heavier targets and higher thresholds, while the BULLKID limits extend to $0.55$~GeV/$c^2$. Below $\sim0.6-0.7$~GeV/$c^2$, the BULLKID limits on the magnetic dipole, electric dipole, millicharge and charge-radius interactions are the only nuclear-recoil constraints shown. At higher masses they are weaker than the recast limits by two to three orders of magnitude, as expected from the $3.79 ~\mathrm{g\cdot days}$ surface exposure. The CRESST-III, SuperCDMS and DarkSide-50 curves are reinterpretations of published spectra and are shown for context. To the best of our knowledge, these results are the first limits below 1~GeV/$c^2$ set by an experiment on surface and derived from its own energy spectrum.

Beyond mass reach, a silicon target is complementary to the other
targets shown, since the rates of the different interactions scale
differently with the nuclear mass, charge and spin. Being lighter than argon, germanium and xenon, the silicon nucleus is better matched kinematically to sub-GeV dark matter since at $m_\chi = 1$~GeV/$c^2$ the maximum recoil energy is about 40\% higher than in argon.  With the same 155~eV threshold, elastic recoils in argon would only be accessible above 0.65~GeV/$c^2$, compared with 0.55~GeV/$c^2$ in silicon. In addition, natural silicon is 95\% spin-zero, so the BULLKID limits constrain only the charge-coupled coefficients ($c_1^N$, $c_5^N$, $c_8^N$ and $c_{11}^N$), whereas for fluorine and xenon, and to a lesser extent germanium, the spin-dependent contributions of the magnetic-dipole and anapole couplings ($c_4^N$, $c_6^N$ and $c_9^N$) also enter. Measurements on several targets would therefore be needed to identify the interaction behind a possible signal.

\section{\label{sec:conclusions}Conclusions}

Constraints on electromagnetic dark matter properties have been derived using data collected with the BULLKID cryogenic silicon detector prototype operated on surface within a non-relativistic effective field theory framework. Upper limits at 90\% confidence level were obtained for anapole, magnetic dipole, electric dipole, millicharge, and charge-radius interactions.

The measurement demonstrates the potential of KID-based silicon detectors for low-threshold nuclear-recoil searches of light dark matter. Despite being obtained with a prototype operated above ground and with moderate shielding, it constrains momentum-dependent interactions down to $0.55$~GeV/$c^2$ with a gram-scale exposure. This motivates the development of the underground BULLKID-DM experiment at LNGS, where substantially lower background and higher exposure are expected.

\section{Acknowledgements}
\begin{acknowledgments}
This work was supported by the INFN, Sapienza University of Rome and co-funded by the European Union (ERC, DANAE, Grant No. 101087663). We further acknowledge the support of the Doctoral School “Karlsruhe School of Elementary and Astroparticle Physics: Science and Technology”, the SECIHTI Project No. CBF-2025-I-1589 and DGAPA UNAM Grant No. IN102326. Views and opinions expressed are however those of the author(s) only and do not necessarily reflect those of the European Union or the European Research Council. Neither the European Union nor the granting authority can be held responsible for them. We acknowledge the support of the PTA platform for the fabrication of the device. We thank A. Girardi and M. Iannone of the INFN Sezione di Roma for technical support.
\end{acknowledgments}

\bibliographystyle{apsrev4-1}
\bibliography{apssamp}

\end{document}